\pdfoutput=1
\documentclass[%
 reprint,
 amsmath,amssymb,
 aps,
 prab,
]{revtex4-2}

\usepackage{graphicx}%
\usepackage{dcolumn}%
\usepackage{bm}%
\usepackage[dvipsnames]{xcolor}

\providecommand{\texorpdfstring}[2]{#1}
\providecommand{\Nstep}{{\textcolor{Orange}{\bm{N}}}}

\begin{document}

\title{Scaling Backward-Differentiable Beam Dynamics Simulations\\ with the Adjoint Method: Reversibility Is All You Need}

\author{Axel Huebl}
 \email{Contact author: axelhuebl@lbl.gov}
\author{Chad E. Mitchell}%
\affiliation{%
 Lawrence Berkeley National Laboratory\\
 Berkeley, California 94720, USA
}%

\date{\today}

\begin{abstract}
Backward-differentiable beam dynamics simulations compute gradients with respect to many beam and lattice parameters at a computational cost that does not grow with the number of parameters, which makes them attractive for inverse problems and digital twins of particle accelerators.
Today's implementations store all intermediate simulation states on a so-called tape, whose memory grows linearly with the number of tracking steps, which limits the length and fidelity of simulated beamlines.
This work introduces a tape-free adjoint method for particle tracking.
With reversible maps, the backward pass recovers each simulation state from the next one by tracking through each element in reverse, and the required memory stays constant in the number of tracking steps.
Maps that are also symplectic bound the floating-point round-off error that each backward step adds.
The method extends the beam dynamics code ImpactX, with element-wise vector-Jacobian products derived symbolically from its existing high-performance implementation, which supports distributed-memory parallelism on many CPUs and GPUs.
For $10\,$M particles and the longest lattice that a tape-based code can compute on one GPU before running out of memory, its memory overhead is already more than $80$ times the constant overhead of this method.
The forward and backward pass together take only $3.6$ times as long as a gradient-free simulation, tested with $200$ parameters and independent of their number.
In a model of the Integrable Optics Test Accelerator (IOTA) storage ring, the implementation was used to adjust $39$ quadrupoles with synthetic errors for integrable motion over $1{,}000$ turns with $1\,$M particles in about $1.5$ minutes on four GPUs, where a tape would need multiple TiB of memory.
This work also describes how to extend the method to include collective effects with well-known particle-in-cell primitives.
\end{abstract}

\maketitle

\section{Introduction}\label{sec:intro}

Differentiable simulations are of significant interest in accelerator and beam physics, as a fundamental technique to bridge first-principles modeling with machine learning (ML) methods~\cite{ABP-Roadmap-2023,Edelen2024MLAccelReview}.
They underpin methods that can help to optimize over high-dimensional parameter spaces~\cite{Rajput2025MLST}, speed up Bayesian optimization~\cite{Roussel2024BO,Boltz2025SciRep}, efficiently solve hard inverse problems, such as phase space reconstruction~\cite{Roussel2023PRL,Roussel2024PRAB,Hoover2023PRR} or alignment problems in beamlines~\cite{Kaiser2024PRAB}, train calibrations that close the ``sim2real'' gap with experimental measurements~\cite{Edelen2024MLAccelReview}, and are an effective method to train fast surrogates that are needed for the operational requirements of digital twins~\cite{NASEM2024DigitalTwins,Kuklev2025DigitalTwin,BlastSynapse}.
Additionally, they are used to study dynamic apertures and space-charge envelope instabilities~\cite{Qiang2025a,Qiang2026PRAB}, and can make simulation-based inference more sample efficient~\cite{CranmerPNAS2020,Brehmer2020PNAS}.

Optimization in accelerator modeling today either uses gradient-free optimizers~\cite{Xopt,Optimas,Roussel2024BO} or obtains gradients from finite differences or forward-mode differentiable simulations~\cite{Makino2006COSY,Deniau2015GTPSA,Deniau2024MADNG,Signorelli2025GTPSAjl,Qiang2023DiffSC,Qiang2026CPC,Wan2024JuTrack}.
For high-dimensional problems, these methods struggle to scale in runtime, since the number of simulations~\cite{Roussel2024BO} or the cost of each forward-mode differentiable simulation grows with the number of parameters~\cite{Griewank2008AD}, e.g., when optimizing over many beam or beamline parameters in parallel.
Today's backward-differentiable methods in accelerator modeling~\cite{Kaiser2024PRAB,Gonzalez2023IPAC,Huhn2025PRAB}, on the other hand, handle high-dimensional problems and compute gradients with respect to many parameters over short beamlines, but at the cost of prohibitively large memory growth with simulation steps and operations, and are unable to solve relevant problem sizes with collective effects like space charge from first principles~\cite{Dhamrait2026PASC}.

In this work, the \emph{reversibility} of the numerical maps used for particle tracking is exploited to underpin a backward pass that recovers each intermediate state of a simulation from the next one with a readily available inverse map.
With this approach, the driver of memory growth in existing methods (storage of all intermediate simulation states on a so-called tape in memory) can be avoided.
The approach in this work is related to adjoint methods, which are long-established in other fields of computational science~\cite{LeDimetTalagrand1986,Jameson1988Adjoint}.
Recent work on neural ordinary differential equations (ODEs)~\cite{Zhuang2021MALI,McCallum2026NeurIPS}, in cosmology~\cite{Li2024ApJS}, and in molecular dynamics~\cite{Greener2024RMS} similarly exploits the reversibility of the dynamics for memory-efficient gradient computation.

\newpage%
In order to solve high-dimensional problems efficiently, this paper shows how to scale backward-differentiable beam dynamics simulations to the needed machine sizes of large-scale particle accelerators and contributes:
\begin{enumerate}
  \itemsep0em
  \item a tape-free approach to backward-differentiable beam dynamics modeling, with $\mathcal{O}(1)$ memory in the number of steps,
  \item a high-performance, Message Passing Interface (MPI)-parallel implementation in ImpactX~\cite{Huebl2022NAPAC,ImpactX_RTD}, for CPUs and GPUs,
  \item an upgrade path for existing high-performance computing (HPC) implementations to differentiability without rewriting them~\cite{Huebl2025NAPAC}, and
  \item a description of how to extend tape-free differentiable modeling to collective effects and particle-in-cell (PIC) codes.
\end{enumerate}

\section{Background}\label{sec:background}

Differentiability refers to the ability to calculate derivatives with respect to $P$ user-selected input parameters $\Theta \in \mathbb{R}^P$ (e.g., vector of quadrupole strengths, initial beam distribution parameters, charge, reference energy) alongside the forward prediction of a simulation.
Dynamic simulations are expressed as a sequence of $N$ operations, where each current simulation state $z_n$ produces the next state $z_{n+1}$ by applying the operation $\Phi_{n+1}$ (e.g., elementary operation, nonlinear map):
\begin{align}
  & z_0 \xrightarrow{\Phi_1} z_1 \xrightarrow{\Phi_2} z_2 \xrightarrow{\Phi_3} \cdots \xrightarrow{\Phi_{N}} z_N\\
  z_N &= \Phi_{N}(\Phi_{N-1}(\cdots\Phi_1(z_0, \Theta)\cdots, \Theta), \Theta).\label{eq:opcomposite}
\end{align}
For studying the 6D phase space dynamics of an ensemble of $N_\text{part}$ particles in a beam, that state is $z_n \in \mathbb{R}^{6 N_\text{part}}$.
For the fundamental optimization problem in machine learning, one further defines an objective through the so-called loss function $L(z_N) \in \mathbb{R}^K$ (not to be confused with particle losses), usually with $K=1$, as a function of the final state $z_N$, e.g., the norm of a point-wise comparison between an ideal model and a measurement on each pixel of a particle detector. This loss function is minimized in neural network (NN) training, where many millions of weights of a NN take the role of $\Theta$.

\subsection{Forward and Reverse Mode Differentiation}\label{sec:background:modes}

Define the Jacobian of the operation $\Phi_{n+1}$ for step $n+1$, evaluated at the current state $z_n$ as
\begin{align}
    \mathbf{M}_{n+1} = \partial \Phi_{n+1} / \partial z |_{z_n} \in \mathbb{R}^{6 N_\text{part} \times 6 N_\text{part}}.
\end{align}
With the composite function in Eq.~\eqref{eq:opcomposite}, the chain rule propagates the derivative of the state $\dot{z}_n \in \mathbb{R}^{6 N_\text{part}}$ along a direction $v \in \mathbb{R}^P$ in parameter space as
\begin{align}
  \dot{z}_{n+1} &= \mathbf{M}_{n+1} \dot{z}_n + \partial \Phi_{n+1} / \partial \Theta |_{z_n} \cdot v,  \label{eq:tangent}\\
  \dot{z}_0 &= \partial z_0 / \partial \Theta \cdot v.  \notag
\end{align}
A unit vector $v = e_i$ extracts the sensitivity of the state to a single parameter $\Theta_i$ (one column of the Jacobian $\partial z_n / \partial \Theta$), while a non-unit $v$ yields a directional derivative along a custom perturbation (e.g., a quadrupole alignment offset that affects all downstream dynamics of the beam).
Each operation $\Phi_n$ has $P_n$ parameters (e.g., $P_n = 2$ for the length and strength of a quadrupole), so at most $P_n$ columns of $\partial \Phi_n / \partial \Theta$ are nonzero.

The chain rule to calculate the derivative $\partial L/\partial \Theta$ can be evaluated in two ways~\cite[Ch.~3]{Griewank2008AD}.
In \textit{forward mode}, one starts a pass from $\dot{z}_0$ and pushes the directional derivative of the state (tangent vector) $\dot{z}_n$ alongside the simulation state forward through each step, like a perturbation, following Eq.~\eqref{eq:tangent}.
If $\Theta$ has $P$ parameters one needs $P$ tangent vectors to extract each $\partial L / \partial \Theta_i$, since each tangent vector only yields the derivative of the loss along one direction, $\partial L / \partial \Theta \cdot v = \partial L / \partial z_N \cdot \dot{z}_N$.
In \textit{reverse mode}, one starts after one forward pass (simulation) from $\partial L / \partial z_N$ (the derivative of the loss with respect to the final state) and accumulates backward through each step.
If $L$ is scalar, then one needs only one backward pass, regardless of how many parameters $\Theta$ has, and its compute cost is a small multiple of that of the forward pass~\cite[Sec.~4.6]{Griewank2008AD}.
This is a very common situation for optimization problems with high-dimensional inputs and neural network training~\cite{Baydin2018JMLR}.

In beam dynamics modeling, an established practice for forward-mode differentiation is the so-called truncated power series algebra (TPSA) and its generalized form (GTPSA)~\cite{Berz1987NIMA,Berz1989PartAccel,Makino2006COSY,Forest2002PTC,Deniau2015GTPSA,Deniau2024MADNG}.
Scalar forward-mode automatic differentiation (AD)~\cite{Griewank2008AD} needs $P$ forward passes, one per parameter, which are independent of each other and can run in parallel.
TPSA and GTPSA can compute higher-order derivatives, and when truncated at first order in $\Theta$, they compute the gradient in one forward pass as a vector forward mode~\cite{Griewank2008AD}.
However, the compute costs and memory of this pass are also linear in $P$~\cite{Deniau2015GTPSA}.

\subsection{A Memory Wall in Tape-Based Reverse Mode}\label{sec:background:memwall}
For the backward pass, additionally define the adjoint state $\bar{z}_n$ (also called the cotangent vector) as the row vector:
\begin{align}
  \bar{z}_n &= \partial L / \partial z_n \quad \in \mathbb{R}^{K \times 6 N_\text{part}}.
\end{align}
For scalar $L$ ($K=1$) this is a long row vector with one entry for each position and momentum component of every particle, expressing how a small perturbation in state $z_n$ would change the final loss $L$, i.e., the sensitivity of $L$ to $z_n$.
In the backward pass, one propagates this adjoint state, starting from $\bar{z}_N$, alongside the parameter Jacobian
\begin{align}
    \bar{\Theta} = \partial L / \partial \Theta \quad \in \mathbb{R}^{K \times P},
\end{align}
by multiplying $\bar{z}_{n+1}$ with the forward Jacobian from the right:
\begin{align}
  z_{n+1} &= \Phi_{n+1}(z_n, \Theta),\\
  \bar{z}_n &= \bar{z}_{n+1} \mathbf{M}_{n+1}.
\end{align}
This multiplication of a row vector times a matrix is a vector-Jacobian product (VJP): going backward from the derivative of $L$ with respect to the final beam state, one multiplies the new sensitivities in step $n$ by the already calculated sensitivities from step $n+1$.
Step $n$ contributes to the total parameter Jacobian starting from $\bar{\Theta}_N = 0$ via:
\begin{align}
  \bar{\Theta}_n &= \bar{\Theta}_{n+1} + \bar{z}_{n+1} \cdot \partial \Phi_{n+1} / \partial \Theta |_{z_n}, \label{eq:accumulate}\\
  & n = N-1, \dots, 0, \notag\\
  \bar{\Theta} &= \bar{\Theta}_0 + \bar{z}_0 \cdot \partial z_0 / \partial \Theta, \notag
\end{align}
accumulating how $L$ changes due to dependence of the current step $n$ on the $P$ parameters in $\Theta$.
The intermediate derivative $\bar{\Theta}_n$ of $L$ with respect to $\Theta$ for a fixed state $z_n$ includes only the parameter dependence of the steps $n+1, \dots,N$.
For example, if $\Theta$ are the quadrupole strengths of a beamline, the entries of $\bar{\Theta}_n$ for quadrupoles upstream of step $n$ are still zero.
Each backward step $n$ thus needs the adjoint $\bar{z}_{n+1}$, which exists only in the backward pass, in addition to the state $z_n$ of the forward pass, at which $\mathbf{M}_{n+1}$ and $\partial \Phi_{n+1} / \partial \Theta$ are evaluated.

Using AD, the Jacobian of operations $\Phi$ can be derived.
But in the state $z_n$ lies the challenge and prohibitive scaling of current realizations:
In order to accumulate $\bar{\Theta}$ in Eq.~\eqref{eq:accumulate} from back to front of a simulation, current approaches store and keep the full simulation state $z_n$ of all $N$ operations $\Phi_n$, while running the forward simulation, writing a so-called memory tape~\cite[Ch.~4]{Griewank2008AD}.
Notably, the adjoint $\bar{z}_{n}$ is simply overwritten during the backward pass, similar to the simulation state $z_n$ in a traditional, gradient-free simulation.

Common AD frameworks, e.g., PyTorch~\cite{PyTorch} and JAX~\cite{JAX}, write to this tape per \emph{elementary} operation (e.g., additions and multiplications), and there are many such operations per beamline element, so $N$ grows quickly with beamline length.
Compilers like \texttt{torch.compile}~\cite{Ansel2024ASPLOS} fuse some of these operations and recompute cheap intermediate values in the backward pass, which reduces the size of the tape, but it still grows linearly with $N$ (Sec.~\ref{sec:results:scaling}).
In practice, one runs out of memory linearly with the number of operations $N$, which limits the maximum length of beamlines or the fidelity with which they can be modeled (e.g., transfer lines, short linacs~\cite{Kaiser2024PRAB,Roussel2023PRL} or approximate maps over many elements).
With collective effects like space charge, the tape additionally grows with the number of particles and mesh cells for every kick~\cite{Dhamrait2026PASC}, which is prohibitive for realistic problem sizes.
A routinely applied relief is checkpointing~\cite{Griewank2000Revolve}~\cite[Ch.~12]{Griewank2008AD}, which trades maximum memory usage for recomputation.
Checkpoints on disk~\cite{Stumm2009SISC,Aupy2016SISC} additionally lower the memory throughput to slower disk bandwidths, and the disk will eventually also run out of space.
In this work, the granularity of $\Phi_n$ in Eq.~\eqref{eq:opcomposite} becomes a choice, since the method composes naturally by reversing whole element maps or their slices, and can do the same for PIC algorithms (Sec.~\ref{sec:discussion:collective}).

\subsection{Adjoint Methods}\label{sec:background:adjoint}

As the tape is the limiting factor on scalability, one would like to avoid storing the forward state $z_n$ for all $N$ altogether by finding an effective set of operations that can reverse a simulation after a single forward run, recovering the needed states on-the-fly.
Adjoint methods compute gradients by solving an auxiliary equation for the adjoint state, e.g., in atmospheric science~\cite{LeDimetTalagrand1986} and computational fluid dynamics~\cite{Jameson1988Adjoint}, and have been used in beam physics for sensitivity studies, e.g., for electron guns~\cite{Antonsen2019Adjoint} and envelope models~\cite{Dovlatyan2022FRT}.
Generally, they also need the states of the forward simulation and store them~\cite{LeDimetTalagrand1986}, unless the states can be recovered during the backward pass, as in this work.
Antonsen et al.~\cite{Antonsen2019Adjoint} derive the adjoint of the continuous equations of motion from their symplectic structure and evaluate it with time-reversed runs of a steady-state gun code with a small, finite perturbation of the final particle coordinates, whereas this work differentiates the discrete maps of the simulation and its gradients are exact up to floating-point round-off.

\begin{table*}[hbt]
\caption{\label{tab:memory}Memory held by each method and computational cost of the parameter gradient $\bar{\Theta}$ ($K=1$) for a simulation of $\Nstep$ operations with $N_\text{part}$ particles and $P$ parameters.
TPSA/GTPSA are counted at first order in $\Theta$ (see: Forward mode, $P$ directions per pass), for which at total truncation order $d$, each output carries $\binom{6+d}{d} + P\binom{5+d}{d-1}$ coefficients~\cite{Deniau2015GTPSA}.
Checkpointing follows Refs.~\cite{Chen2016Sublinear} ($\sqrt{\Nstep}$) and~\cite{Griewank2000Revolve} (binomial).
The $\mathcal{O}(P)$ memory of $\bar{\Theta}$ is the same for all gradient methods and not listed.
}
\begin{ruledtabular}
\begin{tabular}{llll}
Method & Held in Memory & Memory & Compute Cost of $\bar{\Theta}$ \\
\hline
Gradient-free forward pass & $z_n$ & $\mathcal{O}(N_\text{part})$ & \emph{unsupported} \\
Forward mode, one direction per pass & $z_n$, $\dot{z}_n$ & $\mathcal{O}(N_\text{part})$ & $\mathcal{O}(P \cdot \Nstep \cdot N_\text{part})$ \\
Forward mode, $P$ directions per pass & $z_n$, $P$ tangents $\dot{z}_n$ & $\mathcal{O}(P \cdot N_\text{part})$ & $\mathcal{O}(P \cdot \Nstep \cdot N_\text{part})$ \\
Tape-based reverse mode & tape of $\Nstep$ operations & $\mathcal{O}(\Nstep \cdot N_\text{part})$ & $\mathcal{O}(\Nstep \cdot N_\text{part})$ \\
Checkpointing, $\sqrt{\Nstep}$ & $\sqrt{\Nstep}$ states & $\mathcal{O}(\sqrt{\Nstep} \cdot N_\text{part})$ & $\mathcal{O}(\Nstep \cdot N_\text{part})$ \\
Checkpointing, binomial & $\log \Nstep$ states & $\mathcal{O}(\log \Nstep \cdot N_\text{part})$ & $\mathcal{O}(\Nstep \log \Nstep \cdot N_\text{part})$ \\
This work (reversible) & $z_n$, $\bar{z}_n$ & $\mathcal{O}(N_\text{part})$ & $\mathcal{O}(\Nstep \cdot N_\text{part})$ \\
\end{tabular}
\end{ruledtabular}
\end{table*}

Related works on neural ODEs can recover the state by integrating backward in time~\cite{Chen2018NeuralODE}, but only a reversible integrator prevents backward trajectories from deviating from their forward pass~\cite{Zhuang2021MALI}.
Any integrator that computes the next state only from the current one (e.g., Euler, Runge-Kutta) can be made reversible by coupling two copies of the state, doubling both the memory for the state and the computational cost of the forward pass~\cite{McCallum2026NeurIPS}.
Alternatively, symplectic adjoint methods for neural ODEs can recover exact gradients as well, but their memory still grows with the number of steps~\cite{Matsubara2021SymplecticAdjoint}.
The approach of invertible neural networks~\cite{Gomez2017RevNet} accumulates floating-point error in the reconstruction, and with affine coupling layers its inverses can explode without Lipschitz regularization~\cite{Behrmann2021ExplodingINN}, whereas the reversible maps used here need no training and, if also symplectic, accumulate only bounded machine-$\varepsilon$ round-off per step.
In cosmology, a differentiable particle-mesh N-body code recovers the states of its backward pass by reverse time integration with a leapfrog integrator, with memory that does not depend on the number of time steps~\cite{Li2024ApJS}.
Recent work in molecular dynamics~\cite{Greener2024RMS} similarly exploits reversibility for gradient computation, but periodically restores stored states to stop a gradual drift of its backward pass from floating-point round-off, so its memory still grows linearly with $N$.

\section{Adjoint Method for Beam Dynamics}\label{sec:method}

The approach in this paper is based on developing adjoint methods for beam dynamics simulations, exploiting properties of the underlying Hamiltonian physics.
Contemporary numerical methods in beam dynamics modeling such as exact Hamiltonian maps and thin-lens kicks~\cite{Forest2006JPA}, Yoshida integrators~\cite{Yoshida1990PLA}, Strang splitting~\cite{Strang1968SINUM} and leapfrog methods are both symplectic and reversible~\cite{Forest2006JPA,Hairer2006GNI}.
Symplecticity is a property that is stronger than the preservation of phase-space volume in Liouville's theorem, where in 6D beam dynamics problems it also preserves the Poincar\'e integral invariants~\cite{Hairer2006GNI} (e.g., the three eigen-emittances for linear transport~\cite{Dragt1992PRA}), avoids nonphysical drifts over many turns in rings, and retains geometric features of the dynamics required to model resonances and estimate the dynamic aperture.
Additionally, every symplectic map is also invertible, and its inverse is also symplectic.

\subsection{Reversibility and \texorpdfstring{$\mathcal{O}(1)$}{O(1)} Scaling}\label{sec:method:backsolve}

Fundamentally, one requires only the property of reversibility, which provides the inverse map from the same implementation by reversing the element.
The reversed map $\overleftarrow{\Phi}_{n+1}$ of step $n+1$ inverts the state:
\begin{equation}
    \overleftarrow{\Phi}_{n+1}\big(\Phi_{n+1}(z_n, \Theta), \Theta\big) = z_n .
\end{equation}
For reversible methods, this map can be computed by the same implementation as $\Phi_{n+1}$, just by changing element parameters.
In practice, this means negating the length $\Delta s$ of a thick element, which also traverses $s$-dependent field profiles backward, or negating the field strengths of a thin-lens element.

With this, the simulation states $z_n$ can be recovered instead of stored and restored, effectively providing a backward solve algorithm whose memory requirements stay constant, $\mathcal{O}(1)$, in the number of operations $N$.

Table~\ref{tab:memory} compares the memory and computational scaling of state-of-the-art methods with this work.
Compared to the analytical gradients in differentiable methods, finite differences on top of gradient-free simulations are only approximate, need $\mathcal{O}(P)$ passes, and introduce accuracy issues due to cancellation effects~\cite[Ch.~1]{Griewank2008AD}.

Reversibility alone is sufficient to recover the states of the backward pass, and it also holds for effects that are not symplectic, e.g., for non-conservative effects like wakefields and classical radiation damping, and for the space-charge kicks of common PIC codes (Sec.~\ref{sec:discussion:collective}).
Numerically, symplecticity adds a bound on the round-off error of the state recovery: a symplectic map and its inverse have the same singular values (the Jacobian of a symplectic map and its inverse have the same spectral norm, $\|\mathbf{M}^{-1}_{n+1}\|_2 = \|\mathbf{M}_{n+1}\|_2$, which is the condition number of each step for absolute errors~\cite[Ch.~1]{Higham2002}),
and thus the backward step amplifies errors by no more than the forward step (up to a factor $g$ for elements that change the reference energy, see below).
This follows from the symplectic condition for the Jacobian $\mathbf{M}_{n+1}$, written for the $6\times 6$ block of one particle,
\begin{equation}
    \mathbf{M}_{n+1}^T \mathbf{J} \mathbf{M}_{n+1} = \mathbf{J},    \textrm{~~where~} \mathbf{J} = \begin{pmatrix} 0 & \mathbf{I} \\ -\mathbf{I} & 0 \end{pmatrix},
    \label{eq:symplectic}
\end{equation}
with the $3\times 3$ identity matrix $\mathbf{I}$ and the phase-space ordering $(x, y, t, p_x, p_y, p_t)$, which gives $\mathbf{M}_{n+1}^{-1} = -\mathbf{J} \mathbf{M}_{n+1}^T \mathbf{J}$.
With momenta normalized by a fixed value instead of the reference momentum, Eq.~\eqref{eq:symplectic} holds even when the energy changes.
Codes that normalize the momenta by the reference momentum, such as ImpactX, instead have $\mathbf{M}_{n+1}^T \mathbf{J} \mathbf{M}_{n+1} = g^{-1} \mathbf{J}$ with the gain of the reference momentum $g = p_\text{ref,out} / p_\text{ref,in}$ for elements that change the reference energy, so that $\mathbf{M}_{n+1}^{-1} = -g\, \mathbf{J} \mathbf{M}_{n+1}^T \mathbf{J}$.
The factor $g$ only reverts the change of units of the momenta.
Their round-off errors are divided by $g$ in the forward step together with the momenta, so the relative error of the recovered state is the same as with a fixed normalization.

\subsection{Element-Wise Vector-Jacobian Products}\label{sec:method:vjp}

When developing community beam dynamics codes, algorithmic granularity and composability far beyond elementary operations are needed.
Map updates and collective effects are routinely interleaved (sliced) and new algorithms and physics effects are developed with new science cases.
Here, simulation states and gradients are composed at the level of whole beamline element maps and collective effects, through their VJPs.

For each step, the backward pass needs the reversed map $\overleftarrow{\Phi}_{n+1}$, which recovers $z_n$ from $z_{n+1}$, and the VJP of the forward step at $z_n$, with a state part $\bar{z}_{n+1} \mathbf{M}_{n+1}$ and a parameter part $\bar{z}_{n+1} \cdot \partial \Phi_{n+1} / \partial \Theta$ (Sec.~\ref{sec:background:memwall}).
Both parts come from the same element-wise VJP and are computed together in one pass over the particles.
This VJP can be obtained in several ways (Sec.~\ref{sec:method:sources}).

For a symplectic beam dynamics code, one can furthermore simplify the implementation of the element maps for external fields by using the symplectic structure of their Jacobians.
With Eq.~\eqref{eq:symplectic}, the state part of the VJP becomes
\begin{equation}
  \bar{z}_n^T = \mathbf{M}_{n+1}^T \bar{z}_{n+1}^T = -\mathbf{J}\,\mathbf{M}_{n+1}^{-1}\mathbf{J}\,\bar{z}_{n+1}^T ,
\end{equation}
i.e., a Jacobian-vector product of the inverse step at $z_{n+1}$, between two multiplications with $\mathbf{J}$ that only swap and negate components (and a factor $g^{-1}$ for elements that change the reference energy).
This identity is the discrete form of the reciprocity in Hamilton's equations that Ref.~\cite{Antonsen2019Adjoint} uses for its adjoint.
Notably, the $6\times 6$ blocks of $\mathbf{M}_{n+1}$ do not need to be formed.
For the parameter part, $\partial \Phi_{n+1} / \partial \Theta$ still has to be derived for each element.

The ImpactX implementation does not rely on this identity and derives both parts symbolically (next section).
In both cases, the element-wise VJPs do not need to store additional state for the backward solve, and together with reversed maps between elements, the backward pass writes no tape at all.

\subsection{Gradient Generators}\label{sec:method:sources}

There are many ways to generate the element-wise VJPs from the forward code.
Symbolic derivation from the existing C++ code was chosen for the implementation here.
This was done by automating the generation of C++ adjoint kernels from the forward map.
In a script, the forward C++ code is read via libclang~\cite{Lattner2004CGO}, differentiated via SymPy~\cite{Meurer2017PeerJ}, simplified by common-subexpression elimination, and printed back as C++ functions that match the original, performance-portable kernel structure and enable kernel fusion~\cite{AMReXJOSS2019,Huebl2022NAPAC}.
It also enables visual inspection, just as for manually written code.

Alternatively, in many cases one could differentiate analytical maps manually or use AD tools like Enzyme~\cite{Enzyme,Enzyme2021SC,Enzyme2022SC,Huebl2025NAPAC} or Clad~\cite{Vassilev2015Clad}, which differentiate the code at compile time.
Discrete adjoints for collective effects (Sec.~\ref{sec:discussion:collective}) will be implemented in follow-up work.
For beamline sections or effects that are accelerated with fast surrogates, neural network models can be coupled as in Refs.~\cite{Sandberg2024PASC,Kaiser2024PRAB}, inherently providing both a learned data model of the state push and gradients.
However, these are in general not reversible (Sec.~\ref{sec:discussion:combine}), unlike symplectic variants that are composed of explicitly invertible kicks~\cite{Huang2023IPAC,Wan2025PRAB}.

Since the composition occurs per element, each element can use a different gradient generator as most appropriate for the models and numerics at play.
Regardless of the choice, the same verification steps must be taken to ensure the correctness of the gradients (Sec.~\ref{sec:verification}).

\subsection{Scalable Implementation}\label{sec:method:impl}

For the implementation in this work, the high-performance code ImpactX was chosen~\cite{Huebl2022NAPAC}.
ImpactX is part of the Beam, Plasma and Accelerator Simulation Toolkit (BLAST)~\cite{Huebl2022AAC} and implements a symplectic beam dynamics framework that is performance portable and multi-node parallel for CPUs and GPUs.
While high-performance computing kernels and data structures of ImpactX are written in C++ and leverage solvers from WarpX~\cite{WarpX,Fedeli2022SC} and the AMReX library~\cite{AMReXJOSS2019}, its primary user interface consists of Python bindings that already allow zero-copy data exchange and extensibility~\cite{pyAMReX}.

Each element's backward function (GPU kernel) does three things per particle:
\begin{enumerate}
  \itemsep0em
  \item recover the input state $z_n$, with the reversed map $\overleftarrow{\Phi}_{n+1}$,
  \item propagate the adjoint $\bar{z}_{n+1}$ to $\bar{z}_n$ via the VJP, and
  \item if requested by the user, add the element's $P_{n+1}$ parameter gradients to $\bar{\Theta}$.
\end{enumerate}

For computations, all three are fused into one backward particle pass (Sec.~\ref{sec:method:vjp}).
Fusing the state and parameter parts reuses common subexpressions and minimizes particle memory traffic.
Whenever the reference energy changes in radio-frequency (RF) elements with requested gradients or a gradient with respect to the initial beam energy is needed, the backward pass also carries its adjoint as one extra value per particle.
Multi-device and multi-node support arises naturally, because particle adjoint states $\bar{z}_n$ are inherently parallel and parameter reductions on individual devices (CPUs or GPUs) are simply extended via MPI.

For memory management (Table~\ref{tab:memory}), the backward pass stores, in addition to the states $z_n \in \mathbb{R}^{6 N_\text{part}}$ of gradient-free forward modeling, the adjoints $\bar{z}_n \in \mathbb{R}^{1 \times 6 N_\text{part}}$ as 6 adjoint components per particle, and the parameter gradient $\bar\Theta \in \mathbb{R}^{1 \times P}$.
Additionally, while tracking through an element with requested parameter gradients, a temporary parameter scratch memory of $N_\text{part} \times P_n$ values is allocated that is freed after each operation (element slice update).
For each element slice, the per-particle gradient contributions in the scratch are summed into $\bar\Theta$.
All additional memory scales only with $N_\text{part}$ and $P$ and, importantly, does not grow with the number of simulation operations $N$.
As an optimization, the scratch memory can be avoided with a reduction fused into the VJP update.
Whether this pays off depends on kernel complexity and hardware capabilities: fusing increases register counts that can lead to register spills on CPU and GPU, and on GPU can reduce parallel occupancy.
For elements with many parameters $P_n$, e.g., neural networks, the scratch memory of $N_\text{part} \times P_n$ values would become too large, so the reduction must be fused.
Therefore, the implementation in this work selects scratch memory or fused reduction depending on each element type.

For usability, the forward and backward pass C++ APIs are also exposed to Python.
For this work, the C++ routines of the whole lattice were coupled to PyTorch as one custom differentiable operation (\texttt{torch.autograd.\allowbreak Function}), outside of any performance-critical loops, which composes well in scripts.
Such an operation could also expose a turn, an element, or a slice.
The current approach already enables runtime lattice assembly with different element models and runtime parameter selection, which avoids the need for re- or just-in-time (JIT) compilation.
It also makes it easier to integrate ImpactX into existing artificial intelligence (AI) and ML workflows in Python, e.g., for optimization and reconstruction.

\section{Verification}\label{sec:verification}

Code correctness verification in ImpactX is done on multiple levels.
For the gradient-free implementation, ImpactX elements are already checked for both reversibility and symplecticity errors in automated unit tests.
Physics unit tests (individual functions) and integration tests (whole examples) are always developed alongside new features, e.g., comparing to analytical results.

Starting with this work, as is typical for gradient generators (Sec.~\ref{sec:method:sources}), comparisons to finite differences are performed per element to detect differentiation errors.
Many accelerator elements collapse to drifts for the special case of zero field strengths, which, if implemented as a branch, yields wrong (zero) gradients with respect to the field strength at that point.
These are often removable singularities, for which branch-free implementations are used where possible, and Taylor expansions close to zero where needed.

For architectural portability, results are compared on CPU and GPU and across one or multiple devices (MPI ranks) for invariance.
Additionally, select cases such as the one in the next section are manually compared to other open-source codes such as Cheetah~\cite{Kaiser2024PRAB}.

\section{Numerical Results}\label{sec:results}

With an implementation based on ImpactX, the $\mathcal{O}(1)$-scaling in the number of operations $N$ can be assessed, and its memory and runtime can be compared with a tape-based code.
\subsection{Memory and Wall-Clock Scaling}\label{sec:results:scaling}
The adjoint method implementation in ImpactX is benchmarked on a simple FODO lattice against the differentiable beam dynamics code Cheetah~\cite{Kaiser2024PRAB} (version 0.8.5).
Each FODO cell is $5$\,m long and consists of a focusing and a defocusing quadrupole ($0.5$\,m, $k = \pm 0.8$\,m$^{-2}$), each followed by a $2$\,m drift, for a phase advance of $55.5^\circ$ per cell.
Each element is tracked using one slice, so there are $N = 4$ operations per FODO cell.
The beam consists of $1$\,GeV electrons in a Gaussian distribution matched to the lattice, with geometric emittances of $1$\,nm in $x$ and $y$, and zero energy spread.

\begin{figure}[t]
  \centering
  \includegraphics[width=\linewidth]{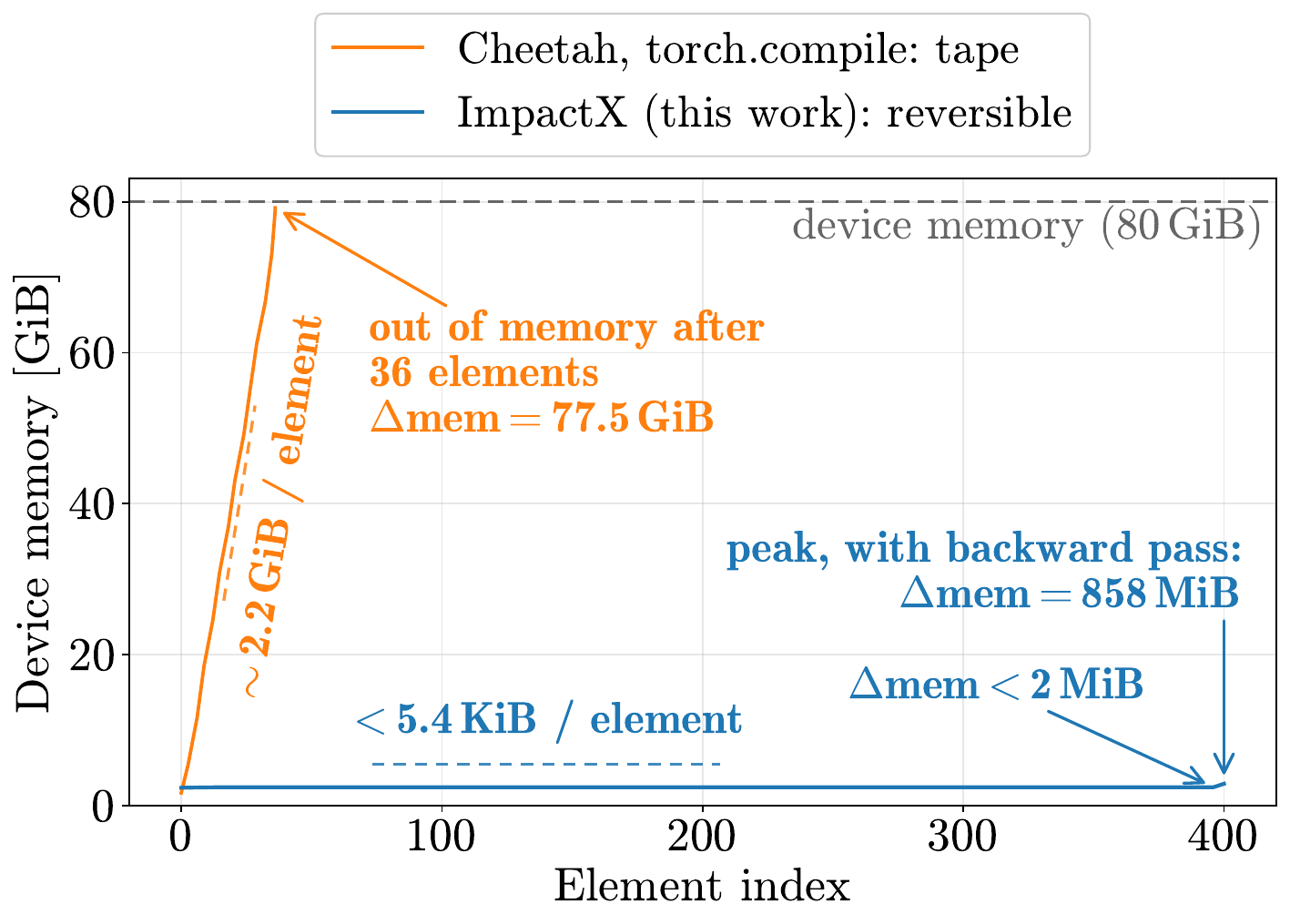}
  \caption{\label{fig:fodo-memory}Peak-memory scaling of backward-differentiable simulations of a matched FODO channel with 100 cells.
  Memory profiling was run on an A100 80\,GB GPU in double precision, using exact drift and chromatic quadrupole models, $10\,$M particles, and two differentiable $k$-parameters per FODO cell.
  The curves show the forward pass, and $\Delta$mem is the peak above the initial memory over forward and backward pass.
  For ImpactX, $\Delta$mem is taken above the memory after the one-time allocation of the adjoint components at the start of the forward pass ($78$\,MiB, Table~\ref{tab:memory-breakdown}).
  A second $\Delta$mem for ImpactX is shown at the last sample before the final beam state is copied into PyTorch tensors at the end of the forward pass.
  Values for the longest lattice that Cheetah completes with $10\,$M particles are listed in Table~\ref{tab:fodo-memory}.}
\end{figure}

Cheetah models the quadrupoles as chromatic and the drifts as exact in its \texttt{drift\_kick\_drift} mode, which uses the methods of Bmad-X~\cite{Gonzalez2023IPAC}, now part of Cheetah.
ImpactX has linear, chromatic and exact models, and the benchmark uses the same models as Cheetah (elements \texttt{ChrQuad}, \texttt{ExactDrift}).
With zero energy spread, the chromatic quadrupoles focus like linear quadrupoles, but they still compute the focusing strength from the energy of each particle.
Each Cheetah element is compiled for the particle count of each run with \texttt{torch.compile}~\cite{Ansel2024ASPLOS,Huebl2025NAPAC}, which in this benchmark is faster and needs about half the memory of PyTorch's default (eager) mode.

The loss function is defined as $L = \sigma_x^2 + \sigma_y^2$, where $\sigma_{x,y}$ denote the rms beam sizes of the final beam.
This choice is arbitrary, since the benchmark evaluates $L$ and its gradients without optimizing it.
Any other scalar function of the final beam, e.g., of its Twiss parameters, would also work, with the same forward and backward tracking.
The final beam sizes, $L$, and its gradients with respect to the quadrupole strengths agree between both codes up to round-off (relative differences below $3\times10^{-13}$ in double precision).
All benchmarks start after a short warm-up, excluding one-time runtime costs such as JIT compilation in Cheetah.
Each run repeats the forward and backward pass four times.
The memory is measured in the first repetition, and the forward and backward wall-clock times are reported for the one of the last three repetitions with the minimum total time.
The results are shown in Fig.~\ref{fig:fodo-memory} and Table~\ref{tab:fodo-memory}:
with $10\,$M particles in the beam, the reversible backsolve implementation in ImpactX maintains near-constant peak memory across $100$ FODO cells while the tape-based approach in Cheetah grows linearly and runs out of device memory after $36$ elements ($9$ FODO cells).
Cheetah completes $9$ FODO cells (Table~\ref{tab:fodo-memory}), at which point ImpactX has $\approx\!83\times$ less memory overhead and uses $\approx\!13\times$ less wall-clock time.
The memory usage of ImpactX does not grow while tracking through the lattice.
It increases once at the start of the forward pass, when the six adjoint components $\bar{z}_n$ per particle are allocated.
ImpactX allocates them before tracking, so that the particle data layout does not change during the simulation.
It increases once more at the end of the forward pass, when the final beam state $z_N$ is copied into PyTorch tensors, and a last time at the start of the backward pass for $\bar{z}_N = \partial L / \partial z_N$ and the parameter scratch (Table~\ref{tab:memory-breakdown}).
These memory increases are independent of $N$ and thus of the number of elements.

\begin{table}[t]
\caption{\label{tab:fodo-memory}Values for the setup of Fig.~\ref{fig:fodo-memory} with $10\,$M particles and the longest lattice that Cheetah completes:
initial and peak device memory usage per GPU (forward and backward pass) and forward, backward, and total wall-clock time.
All runs use two differentiable $k$-parameters per cell and double precision on A100 80\,GB GPUs, with one MPI rank per GPU.}
\begin{ruledtabular}
\begin{tabular}{lrrrrrr}
Code & GPUs & Initial & Peak & Forward & Backward & Total \\
 & & [GiB] & [GiB] & [ms] & [ms] & [ms] \\
\hline
\multicolumn{7}{l}{$9$ FODO cells (36 elements)} \\
Cheetah & 1 & 1.680 & 77.312 & 523.6 & 343.1 & 866.6 \\
This work & 1 & 2.363 & 3.277 & 20.3 & 47.6 & 68.0 \\
This work & 2 & 1.475 & 2.021 & 11.5 & 27.1 & 38.5 \\
This work & 4 & 1.006 & 1.281 & 7.0 & 16.6 & 23.7 \\
\end{tabular}
\end{ruledtabular}
\end{table}

The performance of the primal (gradient-free) computation was studied in a recent paper~\cite{Huebl2025NAPAC}, showing the advantage of using an HPC implementation in C++ and based on AMReX instead of rewriting in a differentiable domain-specific language (PyTorch).
For differentiable modeling, the memory advantage described in this paper finally unlocks problem scales (longer lattices/more turns, higher particle numbers/fidelity) where tape-based reverse mode runs out of memory.
Tapes are currently used, e.g., in Cheetah via PyTorch~\cite{Kaiser2024PRAB}, ADPT via JAX~\cite{Huhn2025PRAB}, SciBmad via a Julia AD backend~\cite{Signorelli2026IPAC}, and JuTrack~\cite{Wan2024JuTrack} if it uses Enzyme's reverse mode.
How many values a tape stores per particle and element is an implementation detail that depends on optimizations like GPU kernel fusion, but its memory still grows linearly with $N$, so a smaller tape only reaches a longer lattice before the memory is full.
The runtime depends on the implementation as well, and there can be cases where reading from a tape outperforms the recomputation with a reversible map, but this saves at most about one forward pass.

\begin{figure*}[htb]
  \centering
  \includegraphics[width=\textwidth]{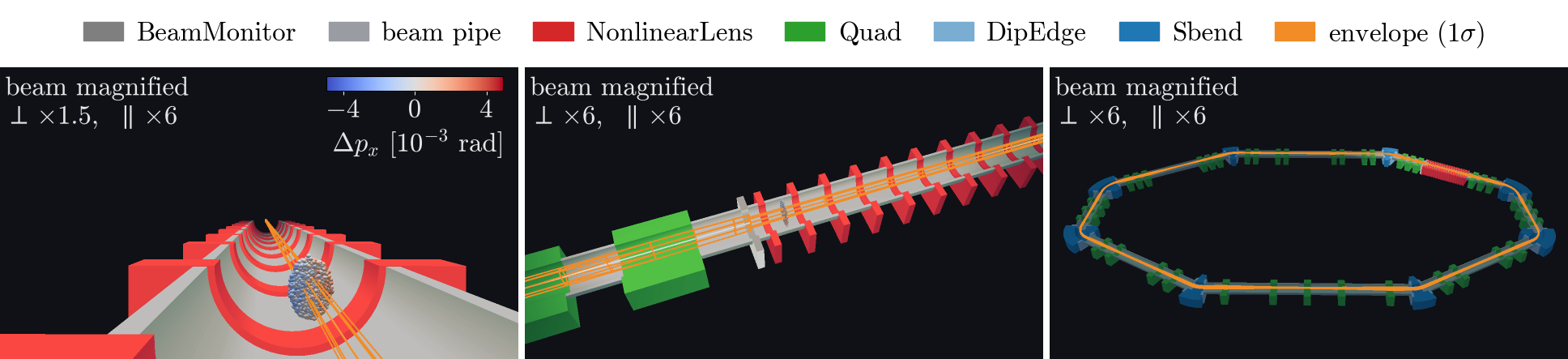}
  \caption{\label{fig:iota-overview}Rendering of the IOTA lattice model in ImpactX (Sec.~\ref{sec:results:iota}) with the beam in the nonlinear insert, in a view along the beam (left), a close-up (center), and the full ring (right). The beam is magnified as indicated, its particles are colored by their horizontal momentum, and the orange lines show its $1\sigma$ envelope. The elements are cut open around the beam pipe.}
\end{figure*}

The choice of varying quadrupole strengths $k$ in this benchmark is just an example.
The same per-element VJPs can deliver gradients for any combination of element configurations (e.g., alignment errors, multipole field strengths, detailed field-map coefficients, neural-surrogate weights) and the initial beam configuration, in a single pass, as explained in Sec.~\ref{sec:method:vjp}.
With only $P = 2$ differentiable parameters for the whole FODO channel, as is physically sufficient for a FODO matching optimization, the big-$\mathcal{O}$ memory scaling of each code is the same as with two independent $k$-parameters per FODO cell.

For distributed-memory (multi-node) parallelism, the analytic VJP path of external-field elements parallelizes independently over particles with MPI~\cite{mpi50}, except for the reduction of the parameter gradients over the ranks, and its results on two and four ranks agree with one rank to machine precision.
With $10\,$M particles, as chosen for the comparison with Cheetah, multiple GPUs are underutilized, and four GPUs reduce the total time by only $2.9\times$ (Table~\ref{tab:fodo-memory}).
In comparison, for $100\,$M particles and $1{,}000$ FODO cells, the forward and backward pass in ImpactX take $68.4$\,s on one GPU and $17.3$\,s on four GPUs, which is a strong-scaling efficiency of $99\%$.

\begin{table}[t]
\caption{\label{tab:memory-breakdown}Device memory of this work above the initial memory for the 1-GPU run of Table~\ref{tab:fodo-memory} ($10\,$M particles), in values per particle ($8$\,B each), rounded.
The column ``Used'' counts allocated buffers.
The column ``Growth'' counts how much the AMReX and PyTorch memory pools grew.
Its total of $12.3$ values per particle matches the peak minus the initial memory in Table~\ref{tab:fodo-memory}, $3.277 - 2.363$\,GiB $= 0.914$\,GiB.}
\begin{ruledtabular}
\begin{tabular}{llrr}
Buffer & Pool & Used & Growth \\
\hline
Adjoints $\bar{z}_n$ & AMReX & 6 & 1 \\
Parameter scratch, $P_n = 2$ & AMReX & 2 & 2 \\
Final state $z_N$, copy & PyTorch & 6 & 6 \\
$\bar{z}_N = \partial L / \partial z_N$ ($x$, $y$) + temp. & PyTorch & 3 & 3 \\
\hline
Total & & 17 & 12 \\
\end{tabular}
\end{ruledtabular}
\end{table}

In computing time, a backward pass with $P = 200$ parameters takes roughly $2.6\times$ as much time as a gradient-free forward simulation with $10\,$M particles, so forward and backward pass together take $3.6\times$ as long.
This is in line with reverse-mode AD, whose compute cost is expected to be a small multiple of the forward simulation, independent of $P$~\cite[Sec.~4.6]{Griewank2008AD}.
The compute cost of forward-mode AD would be about that of $P = 200$ forward simulations.
With $10\,$M to $100\,$M particles, the constant memory overhead is $12$ values per particle ($96$\,B) plus $21$\,MiB.
Six of them are a copy of the final beam state to PyTorch, which could be avoided with more careful bookkeeping.
Table~\ref{tab:memory-breakdown} lists the buffers that use this memory.
The 6 adjoint components and the $P_n = 2$ scratch values per particle (quadrupole length and strength) of Sec.~\ref{sec:method:impl} are allocated in the AMReX memory pool~\cite{Zhang2021AMReX}, which grows on demand in this benchmark.
Five of the six adjoint components reuse memory that the AMReX memory pool kept after the beam setup, so the adjoints need only 1 value per particle of new device memory.
The scratch of the chromatic quadrupoles grows the pool by 2 values per particle.
A fused reduction would avoid this scratch memory, but would slow down their backward kernel (Sec.~\ref{sec:method:impl}).
The other 9 values per particle are PyTorch tensors, and PyTorch uses a similar memory pooling technique for its allocations~\cite{PyTorch}, growing in coarse chunks.
The PyTorch interface copies the final beam state into 6 of them, and the loss function of this benchmark needs the other 3 for its gradient.

\subsection{Restoring Integrable Optics in a Model of the IOTA Ring}\label{sec:results:iota}

The Integrable Optics Test Accelerator (IOTA) at Fermilab is a $40$\,m storage ring (Fig.~\ref{fig:iota-overview}) for the study of nonlinear integrable optics~\cite{Antipov2017IOTA}.
In the design of Danilov and Nagaitsev~\cite{Danilov2010PRSTAB}, a ``bare'' linear lattice is coupled to a nonlinear magnetic insert with a special elliptic potential to provide the transverse particle motion with two invariants, the Hamiltonian $H$ and a second invariant $I$.  The optics design requires that the beta functions are equal in both planes along the length of the insert, and that the linear lattice outside the insert acts in both transverse planes as an axially symmetric thin lens with a specified phase advance.
Any errors in the quadrupole strengths of the linear lattice break these conditions, and $H$ and $I$ are then no longer conserved.
The integrable optics of IOTA therefore relies on achieving beta functions at the insert within $1\%$ and phase advances between insert passes within $10^{-3}$ of their design values~\cite{Romanov2014IPAC,Valishev2021IPAC}.
In IOTA, the baseline focusing was set with LOCO (linear optics from closed orbits)~\cite{Safranek1997LOCO,Romanov2019NAPAC}, which fits quadrupole errors to the measured orbit response.
It was then fine-tuned with turn-by-turn measurements of tunes and phase advances, which brought the beta functions within $3\%$ of their design values~\cite{Valishev2021IPAC}.

\begin{figure*}[htb]
  \centering
  \includegraphics[width=\textwidth]{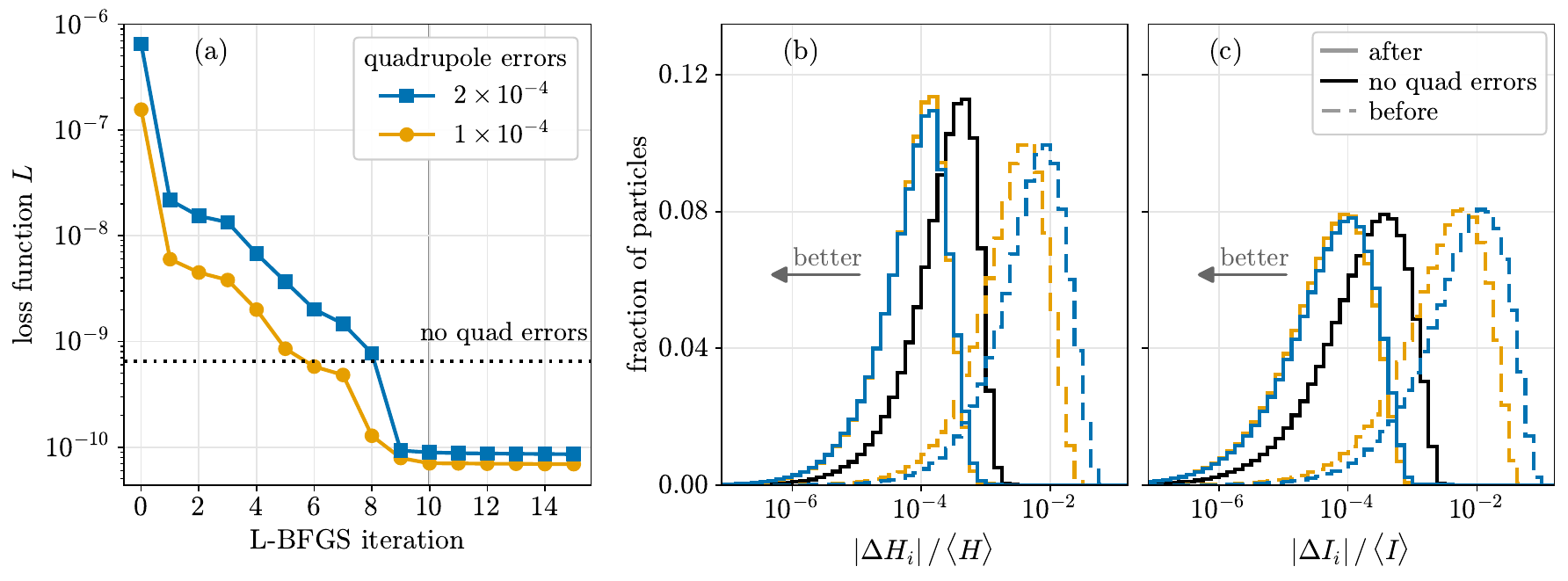}
  \caption{\label{fig:iota}Tuning the $39$ quadrupoles of the IOTA lattice with quadrupole errors for the conservation of $H$ and $I$ (Sec.~\ref{sec:results:iota}).
  (a) Loss function $L$ of Eq.~\eqref{eq:iota-loss} over the first $15$ L-BFGS iterations, for quadrupole errors with rms values of $1\times10^{-4}$ and $2\times10^{-4}$, $1\,$M particles, and $N_\text{turn} = 1{,}000$ turns.
  The dotted line is the value of $L$ without quadrupole errors, and the vertical line marks iteration $10$, after which $L$ levels off.
  (b), (c) Change of $H$ and $I$ per particle after $N_\text{turn}$ turns, relative to their mean values, before (dashed) and after (solid) $10$ iterations of the optimization and without quadrupole errors (black), in logarithmic bins, eight per order of magnitude. Smaller changes conserve $H$ and $I$ better.}
\end{figure*}

With a backward-differentiable model of the full nonlinear ring, the quadrupoles can instead be tuned  directly for the conservation of $H$ and $I$.
This benchmark models the IOTA lattice with the nonlinear insert and $2.5$\,MeV protons as in the ImpactX example of Ref.~\cite{ImpactX_IOTA_Example}, and leaves out space-charge effects for simplicity.
One turn consists of $168$ elements, each tracked as one operation (element slice).
Among the elements are $39$ quadrupoles and a $1.8$\,m nonlinear insert that is approximated as $18$ thin nonlinear lenses.
The strengths of the $39$ quadrupoles are the $P = 39$ parameters of the optimization.
Two cases are tested, in which random relative quadrupole strength errors with an rms value of $1\times 10^{-4}$ or $2\times 10^{-4}$ are added to the design strengths of all $39$ quadrupoles.
For $N_\text{turn}$ turns, a loss function is defined as the mean squared change of both invariants per particle,
\begin{align}
  L = \frac{1}{N_\text{part}} \sum_{i=1}^{N_\text{part}} \Big[ &\big( H_i^{(N_\text{turn})} - H_i^{(0)} \big)^2 \notag\\
  &+ \big( I_i^{(N_\text{turn})} - I_i^{(0)} \big)^2 \Big],
  \label{eq:iota-loss}
\end{align}
with both invariants evaluated in the dimensionless form of Eqs.~(8)--(11) of Ref.~\cite{Mitchell2020PRAB} at the entrance of the nonlinear insert.
This loss function depends only on the initial and the final beam state, so one forward and one backward pass over all $N = 168\,N_\text{turn}$ operations give the gradients with respect to all $P = 39$ strengths at once.
The initial beam is a waterbag distribution matched to the lattice, with zero energy spread.
Some of its orbits at large $H$ are chaotic in the lattice with errors, and their contributions to the gradient diverge over many turns (Sec.~\ref{sec:discussion:chaos}).
The simulation therefore tracks only the regular core of the beam, the particles with $H_i^{(0)} \leq 0.054$, which are $40\%$ of the drawn distribution.

Figure~\ref{fig:iota} shows the optimization for both cases, with $N_\text{part} = 1\,$M particles and $N_\text{turn} = 1{,}000$ turns.
After $10$ L-BFGS iterations~\cite{LiuNocedal1989LBFGS}, $L$ falls from $>10^{-7}$ to \mbox{$<10^{-10}$} (Fig.~\ref{fig:iota}(a)).
The improvement settles and twenty more iterations then only lower $L$ by another $6\%$ and $15\%$, respectively, for the two cases.
Without quadrupole strength errors, the loss function is $L = 6.5\times10^{-10}$.
Both optimization cases even end \emph{below} this value, so the optimized setting is not the design (Sec.~\ref{sec:discussion:twin}).

But why is the optimized result conserving $H$ and $I$ better than the quadrupole-error-free reference design (Figs.~\ref{fig:iota}(b) and~\ref{fig:iota}(c))?
The design of Danilov and Nagaitsev~\cite{Danilov2010PRSTAB} assumes that the focusing strength of the nonlinear insert varies continuously along its length.
The model of the nonlinear insert with $18$ thin lenses conserves $H$ and $I$ only approximately:
Modeled without quadrupole errors, $L$ falls from $6.5\times10^{-10}$ with $18$ thin lenses to $4.4\times10^{-11}$ with $36$ and $3.8\times10^{-12}$ with $72$ thin lenses.
The optimization compensates part of this thin-lens error, too.
With $72$ thin lenses, the optimized strengths reduce $L$ by factors of $340$ and $1{,}400$, to $130$ times the value of $L$ for the design.
During the optimization, each differentiable simulation performs a forward and a backward pass.
After the backward pass, each particle (of the regular core) recovers its six initial phase-space coordinates in $z_0$ very well, to within $2\times10^{-8}$, each coordinate normalized to the rms value of all particles in that coordinate (absolute for $p_t$, which is zero for all particles).

Each evaluation of the gradients needs $40$\,MiB of device memory per GPU above the initial memory ($664$\,MiB), independent of $N_\text{turn}$, and takes $6.7$\,s on four A100 GPUs ($2.6$\,s forward and $4.2$\,s backward), so the $10$ L-BFGS iterations of each optimization, with $13$ evaluations including those of the line search, take about $1.5$\,min.
A tape with only the six coordinates of each particle after every element would already need $7.4$\,TiB of GPU memory.

\section{Discussion}\label{sec:discussion}

This section discusses the limits of the tape-free method and the next steps toward its use with collective effects and measured data.

\subsection{Chaotic Orbits in Long Simulations}\label{sec:discussion:chaos}

The reversible backward pass recovers each state from the next one.
Symplecticity bounds the round-off that each backward step adds, since the inverse map amplifies errors no more than the forward map (Sec.~\ref{sec:method:backsolve}).
Over many steps, the round-off error of the recovered states still grows with the instability of the orbit.
For regular orbits, this growth is slow.
In chaotic regions of phase space, it is exponential in the number of steps, e.g., over the turns of a ring or along a long beamline.
This growth has been used with reverse tracking as a chaos indicator, to aid dynamic aperture estimation~\cite{Hwang2020ChaosDA}.
Table~\ref{tab:iota-recovery} shows this growth for the IOTA lattice of Sec.~\ref{sec:results:iota} with a full waterbag distribution (no cut in $H$), where a forward pass over $N_\text{turn}$ turns is followed by the backward pass and the recovered initial state is compared to the true one.
After $30$ turns, all particles recover to better than $10^{-6}$ of the rms values of their coordinates.
After $1{,}000$ turns, up to $0.7\%$ of the particles do not, and all of them start at large $H$.
Over $1{,}000$ turns, these few chaotic orbits dominate the gradient of the whole beam, since their contributions grow exponentially.

For a chaotic orbit, the true derivative of $L$ with respect to an earlier state, $\bar{z}_n$, grows exponentially with the number of steps from $n$ to $N$, and so does its contribution to $\bar{\Theta}$.
Any exact AD method, including a tape, produces this growth~\cite{Lea2000Tellus}.
The rate is the largest Lyapunov exponent of the orbit, which is the same for a symplectic map and its inverse~\cite[Sec.~5.2b]{Lichtenberg1992Book}.
The reversible backward pass, even with a symplectic method, adds its own reconstruction error at the same rate.
Ref.~\cite{Greener2024RMS} stores the simulation state at a fixed interval during the forward pass and resets the backward pass to it, which would limit this reconstruction error.
But the memory then grows linearly with $N$, albeit significantly slower than a tape.
Tracking only the regular core of the beam, as in Sec.~\ref{sec:results:iota}, or over a shorter simulation length (smaller $N$) limits the growth of both the gradient and the reconstruction error.
Another mitigation method is to cut this growth from chaotic orbits short by defining the loss function on quantities evaluated on a single turn, e.g., the closed orbit and its response as fitted by LOCO~\cite{Safranek1997LOCO}.
The reversible backward pass can evaluate such loss functions at constant memory, and thus for significantly higher particle numbers than tape-based methods, turn after turn, over many turns.

\begin{table}[t]
\caption{\label{tab:iota-recovery}Particles in the full waterbag distribution (no cut in $H$, $10^6$ particles) whose initial state the backward pass recovers with an error above $10^{-6}$, after $N_\text{turn}$ turns in the IOTA lattice of Sec.~\ref{sec:results:iota}.
The first column is the rms value of the random relative errors of the $39$ quadrupole strengths.
The error of a particle is the largest deviation of its coordinates, each relative to its rms value in the beam (without $p_t$, which is zero for all particles).}
\begin{ruledtabular}
\begin{tabular}{crrrrr}
Quadrupole errors & \multicolumn{5}{c}{$N_\text{turn}$} \\
(rms) & 10 & 30 & 100 & 300 & 1000 \\
\hline
0 & 0 & 0 & 6 & 71 & 205 \\
$1\times10^{-4}$ & 0 & 0 & 25 & 1481 & 3349 \\
$2\times10^{-4}$ & 0 & 0 & 63 & 2659 & 6601 \\
\end{tabular}
\end{ruledtabular}
\end{table}

\subsection{Extension to Collective Effects}\label{sec:discussion:collective}

Collective space-charge modeling in beam dynamics can be made backward differentiable, as has been shown recently with a tape-based implementation in Cheetah~\cite{Dhamrait2026PASC}, whose space-charge kick was implemented using the same algorithm as in ImpactX's fast Fourier transform (FFT)-based solver~\cite{HockneyEastwoodBook,QiangPhysRevSTAB2006}.
With space charge, tape-based reverse mode additionally stores $\mathcal{O}(N \cdot N_\text{mesh})$ mesh values for $N_\text{mesh}$ mesh cells~\cite{Dhamrait2026PASC}, while a reversible space-charge step would need only one temporary mesh of $\mathcal{O}(N_\text{mesh})$.
A reversible particle-mesh step with an FFT-based Poisson solver has already been demonstrated for gravity in cosmological N-body simulations~\cite{Li2024ApJS}.
In the PyTorch implementation of Ref.~\cite{Dhamrait2026PASC}, both elementary and slightly higher-level operations (e.g., \texttt{torch.scatter\_add}) were used and auto-differentiated.
To develop full discrete adjoints~\cite{Giles2000FTC} that can leverage high-level PIC primitives~\cite{HockneyEastwoodBook,BirdsallLangdonBook} from a PIC framework like BLAST, one would reuse pairs of self-consistent, optimized, and high-level PIC operations for forward and adjoint (as custom differentiable operations, e.g., \texttt{torch.autograd.Function}), listed in Table~\ref{tab:pic-adjoint}.

\begin{table*}[htb]
\caption{\label{tab:pic-adjoint}Central operations of one step of electrostatic (space-charge kick) and electromagnetic PIC codes and their adjoints in the backward pass, which applies them in reverse order.
$r_i$, $v_i$, $p_i$ and $q_i$ are the position, velocity, momentum and charge of particle $i$, $S$ are the particle shape functions~\cite[Ch.~5]{HockneyEastwoodBook}, $G$ is the discrete inverse Laplacian (e.g., an FFT-based integrated Green's function), and $\nabla_h$ is the discrete gradient (central differences).
With the same $S$, the field gather is the transpose of the charge deposition, and the transpose of the central-difference gradient is the negative discrete divergence.}
\begin{ruledtabular}
\begin{tabular}{ll}
Forward & Adjoint \\
\hline
\emph{Electrostatic (ES)} & \\
Charge deposition, $\rho = S q$ & Gather of $\bar{\rho}$ with $\partial S / \partial r$ \\
Poisson solve, $\phi = G \rho$ & Same solver on the adjoint source, $\bar{\rho} = G \bar{\phi}$, since $G = G^T$ \\
Electric field, $E = -\nabla_h \phi$ & Discrete divergence, $\bar{\phi} = \nabla_h \cdot \bar{E}$ \\
Field gather to the particles with $S$ & Deposition of the particle adjoints to $\bar{E}$ with $S$, and gather with $\partial S / \partial r$ \\
Momentum kick, $p_i \leftarrow p_i + q_i E(r_i) \Delta t$ & Element-wise VJP, and the inverse kick recovers $p_i$ \\
\hline
\emph{Electromagnetic (EM)} & \\
Current deposition, $j = S q v$ & Gather of $\bar{j}$ with $S$ and $\partial S / \partial r$ \\
\parbox[t]{0.38\linewidth}{\raggedright Maxwell field solver, e.g., finite-difference time-domain (FDTD)~\cite{Yee1966}\strut} & \parbox[t]{0.56\linewidth}{\raggedright Same solver backward in time, since the two discrete curls are transposes of each other~\cite{Nikolova2004TMTT}, which also gives $\bar{j}$\strut} \\
Field gather & As for ES, but for $E$ and $B$\\
Particle push, e.g., Boris~\cite{Boris1970,Qin2013PoP} & Element-wise VJP, and the inverse push recovers $r_i$ and $p_i$ \\
\end{tabular}
\end{ruledtabular}
\end{table*}

A space-charge kick changes only the momenta of the particles, and its field is computed from their positions, which the kick leaves unchanged.
Thus, the backward pass can recompute the field from the recovered positions and apply the inverse kick, so the kick is reversible even if it is not symplectic (Sec.~\ref{sec:method:backsolve}).
Common momentum-conserving PIC codes are not symplectic~\cite{Qiang2018PRAB}, since the force that is gathered from $E = -\nabla_h \phi$ is not the exact gradient of the discrete field energy with respect to the particle positions.
A symplectic space-charge kick instead gathers the potential $\phi$ with $\partial S / \partial r$~\cite{Qiang2018PRAB} or uses a spectral model~\cite{Qiang2017PRAB}, which adds the round-off bound of Sec.~\ref{sec:method:backsolve} to the backward pass, at the cost of second derivatives of $S$ in the adjoint.
Additionally, parallel deposition (on GPUs or multi-node MPI) is usually not bitwise reproducible (e.g., atomic additions and contributions to halo cells change the order of floating-point sums), so the recomputed field can differ from the forward one at machine precision round-off level unless the deposition is made deterministic (usually at the cost of performance).
For electromagnetic PIC, the fields are part of the simulation state, and both the FDTD field update~\cite{Yee1966} and the Boris push~\cite{Boris1970,Qin2013PoP} can be reversed step by step, and the field adjoints can be computed with the same FDTD solver~\cite{Nikolova2004TMTT}.

Yet, many physics models commonly used in addition to these core algorithms are not inherently reversible, e.g., because they remove or create particles (e.g., apertures or ionization) or sample discrete random events (e.g., Monte Carlo models of quantum electrodynamics (QED) photon emission~\cite{Fedeli2022NJP} or binary collisions).
Others are reversible, but their reversed update amplifies small errors exponentially, e.g., absorbing field boundaries~\cite{Berenger2007PML} or models of classical radiation damping.
These models will require more research to avoid writing states to tapes (Sec.~\ref{sec:discussion:combine}).
For some, a small record may suffice: the forward pass stores only the removed particles, which ImpactX and WarpX can already collect, and a backward pass could regenerate the numbers of a counter-based random number generator~\cite{Greener2024RMS,McCallum2026NeurIPS}.
Gradients through discrete events additionally need smoothed or score-function estimators, as in differentiable detector simulations~\cite{Kagan2023BranchAD,Aehle2024HepEmShow,Krupa2026Transport}.

Short-range wakefield kicks can be treated in the same way as space charge.
In ImpactX, the particle charge is deposited on a longitudinal mesh and convolved with a given wake function $W(\zeta)$ of the longitudinal distance $\zeta$ between particles using an FFT, and the resulting field changes only the momenta of the particles.
Thus, the wake kick is reversible like the space-charge kick, but it is not symplectic, since the trailing particles are kicked by the leading ones and not vice versa, so the kick is not the gradient of a potential.
The adjoint of the convolution is a convolution with the reversed kernel $W(-\zeta)$, since a causal wake function is not symmetric, unlike $G = G^T$ for space charge.
Steady-state 1D coherent synchrotron radiation (CSR) models~\cite{Saldin1997NIMA} use the same steps involving the derivative of the line density. However, transient CSR depends on the line densities evaluated at previous steps, which cannot be recovered in the backward pass.
They can be stored, at $\mathcal{O}(N_\text{mesh})$ values per step (decoupling storage of a potentially smaller number of $N_\text{mesh}$ mesh cells from a commonly large number of particles), or they can be recomputed from stored states (Sec.~\ref{sec:discussion:combine}).

\subsection{Combination with Non-Reversible Effects or Elements}\label{sec:discussion:combine}
Elements and effects that are not reversible, e.g., neural-network surrogates~\cite{Sandberg2024PASC,Kaiser2024PRAB} or apertures that remove particles, can still be combined with reversible elements and effects that exploit the adjoint method approach.
For such a beamline section or collective effect, the forward pass stores the state at its entrance, and the backward pass recomputes the section from there with a local tape, so that only this section adds memory~\cite[Ch.~12]{Griewank2008AD}.

\subsection{From Synthetic Errors to Digital Twins}\label{sec:discussion:twin}

The benchmark involving the IOTA lattice in Sec.~\ref{sec:results:iota} adds synthetic quadrupole errors to the model and then adjusts the quadrupole strengths with the same model, an optimistic setup that is called an ``inverse crime''~\cite{Colton2019Book,Kaipio2007JCAM} or ``identical-twin'' experiment~\cite{Arnold1986BAMS}.
Several quadrupole settings fulfill the conditions of integrability, so the optimization yields an improved setting, which is in general not unique.
The setup also hides errors of the model, e.g., the optimized strengths in Sec.~\ref{sec:results:iota} partly compensate the thin-lens approximation of the nonlinear insert and conserve $H$ and $I$ worse than the design when the insert is modeled with finer lenses.
In an experiment, the change of $H$ and $I$ per particle is not measurable, and the loss function would instead compare simulated and measured diagnostic signals, e.g., the turn-by-turn positions of a kicked bunch at the beam position monitors~\cite{Valishev2021IPAC}.

More generally, digital twins~\cite{NASEM2024DigitalTwins,Kuklev2025DigitalTwin,BlastSynapse} dynamically calibrate a simulation or ML model with measured data, e.g., to adjust for machine drifts, and use this model to operate the machine.
With many parameters, the calibration requires gradients of a loss function that compares measured and simulated signals.
The benchmark of the tape-free gradient method in Sec.~\ref{sec:results:iota} shows that the gradients for training digital twins can be computed at a few times the cost of a forward simulation, even at lattice lengths and simulation fidelity where a tape runs out of memory.

\section{Conclusion}\label{sec:conclusion}

This work introduces a tape-free adjoint method for particle tracking in accelerators as a means to avoid prohibitive memory growth in tape-based backward differentiation.
With this approach, previously unobtainable scales of simulation length and fidelity become available, with only a few times the computing time of a traditional gradient-free forward simulation, and only constant-sized additional attributes stored per particle.
A possible extension to PIC modeling is also described.

Reversibility is all one needs to remove the tape.
Additionally, symplectic methods bound the floating-point error that each backward step adds.
Over long simulation lengths, chaotic orbits amplify these errors, which can be mitigated in multiple ways (Sec.~\ref{sec:discussion:chaos}).
The reversible adjoint method has been demonstrated as an optional extension in the multi-GPU parallel code ImpactX, which was initially implemented as a gradient-free HPC simulation, showing that MPI-parallel backward-differentiable beam tracking is possible, and that reuse and collaboration on high-performance modeling do not require a rewrite ``from scratch'' in a new programming language~\cite{Huebl2025NAPAC}.  This approach preserves the performance of the existing code and leverages decade-long investments in methods, collaborations, community software stacks, and their validation.

The described PIC components for collective effects are transferable, e.g., they are already shared in BLAST between the codes ImpactX and WarpX for (gradient-free) electrostatic PIC models.
The adjoint method thus also opens up the path for follow-up works to explore an implementation in related domains, e.g., the fully electromagnetic PIC method, relevant in plasma, fusion, space- and astrophysics.

As backward differentiation is a fundamental method in AI/ML, the new method unlocks larger applications in the training and calibration of digital twins, a new approach in beam physics for inverse problem solving, and many more.
By overcoming prior scalability limits in tape-based methods, backward-differentiable modeling is now available at the large machine sizes needed for advanced light sources and in high-energy and nuclear physics.

\begin{acknowledgments}

The authors would like to thank William (Billy) S. Moses, Vassil Vassilev, Remi Lehe, Ryan Roussel, Nikita Kuklev, Jan Kaiser, Ji Qiang and Jean-Luc Vay for fruitful discussions and encouragement.

This work was supported by the Laboratory Directed Research and
Development Program of Lawrence Berkeley National Laboratory, as well as
by the U.S.\ Department of Energy, Office of Science, Office of High
Energy Physics, General Accelerator R\&D (GARD), under Contract
No.~DE-AC02-05CH11231.
This material is based upon work supported by the CAMPA collaboration, a project of the U.S. Department of Energy, Office of Science, Office of Advanced Scientific Computing Research and Office of High Energy Physics, Scientific Discovery through Advanced Computing (SciDAC) program.
This research used resources of the National Energy Research Scientific Computing Center, a DOE Office of Science User Facility supported by the Office of Science of the U.S.\ Department of Energy under Contract No.\ DE-AC02-05CH11231 using NERSC award HEP-ERCAP0035455.
\end{acknowledgments}

\makeatletter\@secpenalty10000\relax\makeatother%
\section*{Data availability}

The source code of the adjoint extension of ImpactX and the scripts, numerical and benchmark data, and instructions needed to reproduce these results are available on Zenodo~\cite{HueblMitchell2026Data}.
This research used the following software versions: CUDA~13.2, CPython~3.12.12, PyTorch~2.14.0, SymPy~1.14.0, libclang~18.1.1, Cheetah~0.8.5, and ImpactX~26.11 with the adjoint extension of this work.

\section*{Conflicts of Interest}
There are no conflicts of interest to declare.

\section*{AI Use Disclosure}
The authors take full responsibility for this work.
Anthropic's Claude Opus 5.5 (xHigh) was used for quality control and wording support of the narrative and for programming assistance with the implementation and benchmarks.
The authors proposed and developed the idea and content.
Where generated texts and code were used, they were produced incrementally in focused iterations, which enabled verification and revision by the authors through manual review and editing.
Where indicated in the narrative, numerical results were verified against another code (Cheetah) and against finite differences.

\bibliography{refs}

\end{document}